\documentclass[aps,pra,notitlepage,superscriptaddress,floatfix,%
twocolumn,longbibliography]{revtex4-2}

\usepackage{amsmath}
\usepackage{amsfonts}
\usepackage{amssymb}
\usepackage{bm}
\usepackage{bbm}
\usepackage{nicefrac}
\usepackage{xcolor}
\usepackage{pifont}
\usepackage{graphicx}
\usepackage{enumerate}
\usepackage{dcolumn}
\usepackage{maybemath}
\usepackage{fancyvrb}
\usepackage{xcolor}

\usepackage{hyperref}
\hypersetup{colorlinks=true,%
linkcolor=blue!45!black,%
citecolor=blue!45!black,%
urlcolor=blue!45!black}

\def\calO{{\mathcal{O}}}

\def\gtilde{g}

\def\dd{{\mathrm{d}}}
\def\ii{{\mathrm{i}}}

\newcommand{\vct}[1]{\vec{#1}}

\newcommand{\bet}{\vec{\beta}}

\newcommand{\sigp}{\vec\sigma\cdot\vec p}
\newcommand{\sigpi}{\vec\sigma\cdot\vec\pi}
\newcommand{\sige}{\vec\sigma\cdot\vec E}
\newcommand{\sop}{\vec\sigma\cdot(\vec E\times\vec p)}
\newcommand{\Sop}{\vec S\cdot(\vec E\times\vec p)}

\newcommand{\scmap}{\;\mapsto\;}

\def\tfrac#1#2{ {\textstyle{\frac{#1}{#2}} } }

\newcommand{\Yc}{\mathcal Y}
\newcommand{\Mden}{\widehat{\mathcal M}}
\newcommand{\stf}{\mathrm{STF}}
\newcommand{\munb}{\mu_N\,\mathrm b}

\newcommand{\vb}{\vec}

\begin{document}


\title{Higher--Order Corrections to the Thomas Precession 
and Breit Hamiltonian of a \\
Spin--3/2 Particle with Magnetic Octupole Moment}

\author{U. D. Jentschura}
\affiliation{Department of Physics and LAMOR,
Missouri University of Science and Technology,
Rolla, Missouri 65409, USA}

\author{B. Ohayon}
\affiliation{The Helen Diller Quantum Center, Department of Physics,
Technion-Israel Institute of Technology, Haifa, 3200003, Israel}

\begin{abstract}
We investigate the relativistic Breit Hamiltonian for a spin-$3/2$
particle with internal structure, coupled to external 
electromagnetic fields. Using quantum–classical correspondence
and Lorentz covariance, we derive the leading contribution to the 
spin–orbit interaction for general spin. Furthermore, we show that, 
for general spin, a careful examination of the relativistic kinematics 
of the Thomas subtraction (Thomas precession) leads to 
a series of higher-order corrections to the 
magnetic-dipole and spin--orbit interactions.
We verify the presence of the higher-order kinematic correction
terms in the sixth-order and eighth-order Foldy--Wouthuysen
Hamiltonians for spin-$1/2$.
Using the irreducible decomposition of the rank-three spin 
tensor in Cartesian coordinates, we determine the functional 
form of the magnetic-octupole term for spin-$3/2$ and 
fix its prefactor by matching it to the classical octupole interaction energy. 
These considerations lead to a compact expression for the spin-$3/2$ Breit Hamiltonian. 
The octupole term is matched against the conventions adopted
in the calculation of hyperfine constants in atomic theory,
and a nontrivial conversion factor is found.
Consistency with the Bargmann--Michel--Telegdi equation in the classical limit is demonstrated.
\end{abstract}

\maketitle

\tableofcontents

\section{Introduction}
\label{sec1}

The spin degrees of freedom of elementary particles are intrinsically linked to
the theory of group representations, particularly those of the Lorentz group.
In this context, Wigner proposed that an elementary particle can be
characterized by an irreducible unitary representation of the Poincar\'e
group~\cite{Wi1939}, thereby associating the particle with a definite value of
spin (see also Ref.~\cite{BaWi1948}). 

In the Standard Model, matter particles (quarks and leptons) are fermions of
spin $S=1/2$, while gauge bosons (photons, gluons, and the $W$ and $Z$ bosons)
have spin $S=1$. The Higgs boson is the only known elementary particle of spin
$S=0$.  Although no truly elementary particle with spin greater than $S=1$ has
been observed, many composite systems exhibit higher spin. Prominent 
spin-3/2 examples include the $\Delta(1232)$ baryon resonances, 
the $\Omega^-$ baryon, and stable light nuclei such as ${}^{7}\mathrm{Li}$, ${}^{9}\mathrm{Be}$, 
and ${}^{11}\mathrm{B}$.  These nuclei are currently being
investigated with high-precision spectroscopic measurements using muonic
atoms~\cite{rathi2026binding, eizenberg2026nuclear, ohayon2024towards}, whose
spectra exhibit enhanced sensitivity to nuclear
properties~\cite{friar1979nuclear, antognini2022muonic, RevModPhys.96.015001,
RevModPhys.54.67}.  A reliable extraction of these nuclear properties requires
accurate theoretical predictions for the transition energies and hyperfine
splittings. This motivates a systematic effective description of spin-$3/2$
particles and their electromagnetic interactions, including the leading
relativistic corrections.

In relativistic field theory, a particle’s mass and spin constrain the choice of Lorentz
representation for its field, which restricts the allowed Poincar\'e-invariant
terms in the Lagrangian; the resulting Euler--Lagrange equations yield the
field equations of motion.  Spinless fields satisfy the Klein--Gordon equation,
which can be rewritten as a spinless Dirac equation with a pseudo-Hermitian
Hamiltonian (see Ref.~\cite{Gross1993} and Eq.~(17) of Ref.~\cite{ZaPa2010}),
while spin-$1/2$ fields obey the Dirac equation. Massive spin-$1$ fields can be
treated within the Duffin--Kemmer--Petiau formalism and related generalized
Dirac equations~\cite{Du1938,Ke1939,Pe1936,YoBl1963,ZaPa2010}, and free
spin-$3/2$ particles are governed by the Rarita--Schwinger
equation~\cite{RaSc1941}.

In the standard (Dirac) representation, the Dirac Hamiltonian contains odd
operators, such as $\vec\alpha\cdot\vec\pi$, that couple the upper (``large'')
and lower (``small'') components of the wave function. It is therefore useful
to expand the relativistic equations systematically in powers of $1/m$
(equivalently, $v/c$ for bound states). A standard approach is the
Foldy--Wouthuysen (FW) transformation~\cite{FoWo1950}, a unitary transformation
that decouples positive- and negative-energy states order by order. For 
spinless and spin-1 particles, the FW procedure is applied after the wave equation has
been written in first-order Hamiltonian form, {\em e.g.}, via the Feshbach--Villars
or Sakata--Taketani formalism~\cite{SaTa1940}.
The resulting leading-order relativistic correction is 
often called the Breit (or Breit--Pauli) Hamiltonian~\cite{Br1929,BeSa1957}.
For a Klein--Gordon particle, it consists of the kinematic correction 
and a charge-radius term (see Ref.~\cite{ZaPa2010}), while for spin-$1/2$ particles, 
the Darwin term and the spin--orbit coupling term appear in addition. 
The spin--orbit term for a spin-1 particle~\cite{Du1938,Ke1939,Pe1936,YoBl1963,ZaPa2010}
involves the spin-1 matrices [$\propto \vec S\cdot(\vec E\times\vec\pi -
\vec\pi\times\vec E)$], and an electric-quadrupole coupling $\propto
Q^{ij}\,\partial^i E^j$ also appears, with $Q^{ij} \propto \tfrac12\{S^i,S^j\}
- \tfrac23\delta^{ij}$. 

It is well 
known~\cite{HaarCurtis1987,Ar1997,CoEtAl2001,Kr2004,RhodesSemon2004,OdVi2011}
that the relativistic Thomas precession~\cite{Th1926,Th1927}, 
via quantum--classical correspondence, yields an important 
contribution to the spin--orbit interaction for spin-1/2 particles.
While the corresponding effect is sometimes referred to 
as the ``Thomas half'', it has been clarified in Ref.~\cite{HaarCurtis1987}
that it is in fact a 
``Thomas subtraction'', and that the factor of one half reflects a numerical coincidence valid for 
electrons with a $g$ factor close to $g_e \approx 2$,
which implies that $g_e/2$ is approximately equal to $g_e-1$.
Here, our aim is to generalize the 
Thomas subtraction to spin-3/2 particles and particles
with arbitrary spin, and to obtain the 
spin--orbit interaction in terms of the 
$g$ factor and the Thomas precession term.
Furthermore, we examine
kinematic corrections parameterized by
the Lorentz factor $\gamma$.
For particles with an internal structure, 
the spin quantum number $S=3/2$ is the
lowest spin for which a magnetic-octupole moment can be nonvanishing, so that a
new multipole term enters the Hamiltonian.
We also calculate the contribution of the magnetic octupole moment
to the Breit Hamiltonian in Cartesian coordinates,
and compare the results with conventions usually adopted 
in atomic physics.

The paper is organized as follows. The spin--orbit term is derived 
in Sec.~\ref{sec2}, by generalizing considerations previously
reported in Refs.~\cite{HaarCurtis1987,Ar1997,Kr2004,OdVi2011}
and Sec.~11.8 of Ref.~\cite{Ja1999}
to arbitrary spin. 
Kinematic corrections for constant fields
are analyzed in Sec.~\ref{sec3}.
The magnetic-octupole term is derived in
Sec.~\ref{sec4}.
In Sec.~\ref{sec5}, we assemble
the complete Hamiltonian, compare it with previous results,
and draw conclusions.
The matching of the octupole term with the conventions
usually adopted for hyperfine constants
is discussed in the Appendix.
We use natural units ($\hbar = c = \epsilon_0 = 1$), 
except when explicitly stated otherwise.

\section{Spin--Orbit Interaction from Lorentz Covariance}
\label{sec2}

\subsection{Definitions}
\label{sec:so-defs}

For a particle with charge $q$, mass $m$, spin operator $\vb S$, and gyromagnetic factor $\gtilde$, 
the magnetic interaction Hamiltonian is
\begin{equation}
H_{\mathrm{mag}} =-\vb\mu\cdot\vb B
=-\gtilde\,\frac{q}{2m}\,\vb S\cdot\vb B\, ,
\label{eq:Hmag}
\end{equation}
which serves as the definition of the $\gtilde$ factor, normalized to the mass of the particle itself (the ``own-mass convention'').
The natural magneton is therefore $|e|/(2m)$, 
where $e$ is the electron charge and $|e|$ its
magnitude (the elementary charge),
rather than the nuclear magneton $\mu_N = |e|/(2m_p)$,
where $m_p$ is the proton mass. Nuclear data are often
quoted as $\vb\mu
=g_I^{(N)}\mu_N\frac{\vb S}{\hbar}$,
where $\vec S = \vec I$ denotes the nuclear spin.
For a nucleus of charge $q=Z\,|e|$, comparison with
Eq.~\eqref{eq:Hmag} gives
$g_I^{(N)}=\gtilde\,Z\frac{m_p}{m}$.
For the proton, $Z=1$ and $m = m_p$, so that both conventions
coincide, $g_p\simeq 5.5857$. For the deuteron,
$g_d^{(N)}\simeq 0.8574$, while $g_d \simeq 1.714$.
The kinetic momentum operator is
\begin{equation}
\label{eq:kinmom}
\vb\pi=\vb p-q\vb A \,.
\end{equation}

\subsection{Semiclassical Hamiltonian}

From relativistic 
kinematics~\cite{HaarCurtis1987,Ar1997,CoEtAl2001,Kr2004,RhodesSemon2004,OdVi2011}
(see also Sec.~11.8 of Ref.~\cite{Ja1999}),
it is well known that successive Lorentz 
transformations into the accelerated rest frame 
of the particle give rise to a Wigner rotation.
In our units, in view of $c=1$, we have 
$\vec v = \vec \beta$ for the velocity
and its ratio to the speed of light, 
and we use the two terms synonymously in the 
rest of the derivations.
One can 
establish that, for an infinitesimal 
velocity increment $\dd \vec\beta^*$ in the 
accelerated rest frame of the particle, a Wigner rotation
angle $\dd\vct\theta_{\rm W}$
is incurred for the axes of a 
standard comoving frame, which is given by
(see Ref.~\cite{Haber2026} and Sec.~11.8 of Ref.~\cite{Ja1999}) 
\begin{equation}
 \dd\vct\theta_{\rm W}
 =\frac{\gamma}{\gamma+1}\bet\times\dd\bet^*,
 \quad
 \dd\bet^*_\parallel=\gamma^2\dd\bet_\parallel,\quad
 \dd\bet^*_\perp=\gamma\,\dd\bet_\perp \,.
\end{equation}
Here, $\dd\bet^*_\parallel$
and $\dd\bet^*_\perp$ are the components of 
$\dd\bet^*$ parallel and orthogonal to $\bet$,
and $\gamma$ is the Lorentz factor.
Then, the infinitesimal Wigner rotation 
angle $\dd\vct\theta_{\rm W}$ is obtained as 
\begin{equation}
 \dd\vct\theta_{\rm W}
 =\frac{\gamma^2}{\gamma+1}\bet\times\dd\bet.
\end{equation}
The rotation of the rest-frame axes 
by the Wigner angle implies that a torque-free
(Fermi--Walker transported) gyroscope (spin-possessing
particle), seen from the standard comoving frame of the 
particle, experiences a rotation
by a Thomas angle $\dd\vct\theta_{\rm T}$ that is opposite to that of the 
Wigner rotation,
\begin{equation}
 \dd\vct\theta_{\rm T} = -\dd\vct\theta_{\rm W},\quad
 \vct\omega_{\rm T}
 =\frac{\dd\vct\theta_{\rm T}}{\dd t}
 =\frac{\gamma^2}{\gamma+1}\,\vct a\times\vct v,
 \quad \vct a=\frac{\dd\vct v}{\dd t}.
 \label{eq:Thomas}
\end{equation}
Here, $\vct\omega_{\rm T}$ is already an angular velocity per unit laboratory time.
We remark that restoring the units would add $1/c^2$ before $\vct a\times\vct v$.
There is no second clock conversion. Specifically, if 
one were to first compute the 
angular velocity in terms of the 
proper time $\tau$, according to $\dd\vct\theta_{\rm T}/\dd\tau$, 
it would be obtained
as $\dd\vct\theta_{\rm T}/\dd\tau = \gamma\,\dd\vct\theta_{\rm T}/\dd t$,
because $\dd t = \gamma \dd \tau$. 
Our Eq.~\eqref{eq:Thomas} is obtained by dividing by $\dd t$
from the outset. 
The spin Hamiltonian 
$H=\vct\omega_{\rm T}\cdot\vct S$ follows 
from the spin commutation relations, 
\begin{equation}
 \frac{\dd\vct S}{\dd t}=\ii[H,\vct S]
 =\vct\omega_{\rm T} \times \vct S \,.
\end{equation}
Thus, $H_{\rm T}=\vct\omega_{\rm T}\cdot\vct S$ in the convention of
Eq.~\eqref{eq:Thomas}. Combining the rest-frame magnetic torque with the
axis rotation gives the spin Hamiltonian
$H_{\mathrm{spin}}^{(t)}$, which describes the time 
evolution in the laboratory reference frame,
\begin{align}
 H_{\mathrm{spin}}^{(t)}
 =& \; -\frac{gq}{2m\gamma}\vct S\cdot\vct B^*
   +\vct\omega_{\rm T}\cdot\vct S
\\
 =& \; -\frac{gq}{2m\gamma}\vct S\cdot\vct B^*
+ \frac{\gamma^2}{\gamma+1}\,\vec S \cdot (\vct a\times\vct v) \,.
 \label{eq:master} 
\end{align}
Here, $\vec B^*$ is the magnetic field 
in the rest frame of the particle.
This separation is consistent with the Thomas--Bargmann--Michel--Telegdi
(Thomas--BMT) description
(see Refs.~\cite{BaMiTe1959,Haber2026}). 
The two terms in Eq.~\eqref{eq:master} use the same clock.

\begin{table*}[th!]
\begin{center}
\begin{minipage}{0.7\linewidth}
\begin{center}
\caption{\label{table1}
Kinematic corrections to the interaction with a constant
magnetic field are compared with the literature, notably
Refs.~\cite{WiMoJe2022,Je2024fw}. The last column gives the part of each term that is linear in $\vec B$.
}
\renewcommand{\arraystretch}{1.93}
\begin{tabular}{c@{\hspace*{1cm}}c@{\hspace*{1cm}}c}
\hline
\hline
Source & FW Term & Magnetic Part \\
\hline
Eq.~(64) of Ref.~\cite{WiMoJe2022}; Eq.~(16) of Ref.~\cite{Je2024fw} 
& $\displaystyle\frac{(\sigpi)^2}{2m}$ & $\displaystyle-\frac q{2m}\vec\sigma\cdot\vec B$ \\[2ex]
Eq.~(66) of Ref.~\cite{WiMoJe2022}; Eq.~(17) of Ref.~\cite{Je2024fw} 
& $\displaystyle-\frac{(\sigpi)^4}{8m^3}$ & $\displaystyle+
\frac{q\vec\pi^{\,2}}{4m^3}\vec\sigma\cdot\vec B$ \\[2ex]
Eq.~(72) of Ref.~\cite{WiMoJe2022}; Eq.~(18) of Ref.~\cite{Je2024fw} 
& $\displaystyle+\frac{(\sigpi)^6}{16m^5}$ 
& $\displaystyle-\frac{3q \; \vec\pi^{\,4}}{16m^5}\vec\sigma\cdot\vec B$ \\[2ex]
Eq.~(19) of Ref.~\cite{Je2024fw} 
& $\displaystyle-\frac{5(\sigpi)^8}{128m^7}$ 
& $\displaystyle+\frac{5q \, \vec\pi^{\,6}}{32m^7}\vec\sigma\cdot\vec B$ \\[2ex]
\hline
\hline
\end{tabular}
\end{center}
\end{minipage}
\end{center}
\end{table*}

We now express the rest-frame field through the laboratory fields.
The Lorentz transformations of the field $\vec B^*$ and the 
acceleration $\vec a$ are given by
\begin{subequations}
\label{eq:Bboost} 
\begin{align}
 \vct B^* =& \; 
 \gamma(\vct B-\vct v\times\vct E)
 -\frac{\gamma^2}{\gamma+1}\vct v(\vct v\cdot\vct B) \,,
\\
 \vct a=& \; 
 \frac{q}{\gamma m}
 \left[\vct E+\vct v\times\vct B-\vct v(\vct v\cdot\vct E)\right].
\end{align}
\end{subequations}
We insert these relations into Eq.~\eqref{eq:master} and use 
the kinematic relation $\vec\pi = m \gamma \vec v$,
%
%
\begin{align}
 H_{\mathrm{spin}}^{(t)}
 =& \; -\frac{gq}{2m\gamma}\vct S\cdot\vct B^*
   +\vct\omega_{\rm T}\cdot\vct S
\nonumber\\
 =& \; -\frac{gq}{2m}\vct S\cdot
       \bigl(\vct B-\vct v\times\vct E\bigr)
\nonumber\\
 & \; +\frac{gq}{2m}\frac{\gamma}{\gamma+1}
       (\vct S\cdot\vct v)(\vct v\cdot\vct B)
\nonumber\\
 & \; -\frac{q}{m}\frac{\gamma}{\gamma+1}
       \vct S\cdot(\vct v\times\vct E)
\nonumber\\
 & \; +\frac{q}{m}\frac{\gamma}{\gamma+1}
       \Bigl[\vct v^{\,2}\vct S\cdot\vct B
              -(\vct S\cdot\vct v)(\vct v\cdot\vct B)\Bigr]
\nonumber\\
 =& \; -\frac{gq}{2m\gamma}\vct S\cdot\vct B
\nonumber\\
 & \; +\frac{q(g-2)}{2m}\frac{\gamma}{\gamma+1}
 \Bigl[(\vct S\cdot\vct v)(\vct v\cdot\vct B)
       -\vct v^{\,2}\vct S\cdot\vct B\Bigr]
\nonumber\\
 & \; +\frac{q}{2m}\left(g-\frac{2\gamma}{\gamma+1}\right)
 \vct S\cdot(\vct v\times\vct E)
\nonumber\\
 =& \; -\frac{gq}{2m\gamma}\vct S\cdot\vct B
\nonumber\\
 & \; +\frac{q(g-2)}{2m^3\gamma(\gamma+1)}
 \Bigl[(\vct S\cdot\vct\pi)(\vct\pi\cdot\vct B)
       -\vct\pi^{\,2}\vct S\cdot\vct B\Bigr]
\nonumber\\
 & \; +\frac{q}{2m^2\gamma}\left(g-\frac{2\gamma}{\gamma+1}\right)
 \vct S\cdot(\vct\pi\times\vct E)\,.
 \label{eq:Hspin}
\end{align}
The identity $\gamma\vec v^{\,2}/(\gamma+1)=1-1/\gamma$
gives the magnetic term proportional to the full $g$ and a second term
proportional to $g-2$. The latter vanishes for $g=2$ or for motion
parallel to $\vec B$.
In agreement with Ref.~\cite{HaarCurtis1987},
we confirm that the Thomas subtraction does not replace $g$ by $g/2$.
While, at leading order,
it replaces $g$ by $g-1$, according to the approximation
\begin{equation}
\label{grepl}
g - \frac{2 \gamma}{\gamma + 1} \approx g - 1 \,,
\end{equation}
a careful analysis of the relativistic kinematics
reveals that the Thomas subtraction
replaces $g$ by $g - 2\gamma/(\gamma + 1)$
[see Eq.~\eqref{eq:Hspin}].
Consequently, for any spin quantum number, the spin--orbit term in the
Breit Hamiltonian, obtained by the replacement given in
Eq.~\eqref{grepl}, must have the form
\begin{equation}
 H_{\mathrm{spin}}^{(t)}
 \to -\frac{gq}{2m} \vct S \cdot \vct B
+\frac{q}{2 m^2} \left( g - 1 \right) \vct S \cdot (\vct \pi\times\vct E) \,.
\end{equation}
Hermitization via the replacement
$\vct S \cdot (\vct \pi\times\vct E) \to \tfrac12 \,
\vct S \cdot (\vct \pi\times\vct E - \vct E \times \vct \pi)$
leads to the sum of the magnetic (M) and
the spin--orbit (SO) contributions to the 
Breit Hamiltonian
\begin{subequations}
\label{eq:HMSO}
\begin{align}
 H_{\mathrm{M+SO}} = & \;
 H_{\mathrm{M}} + H_{\mathrm{SO}}  \,,
\\
 H_{\mathrm{M}} =& \; -\frac{g \, q}{2m} \vct S \cdot \vct B \,,
\\
 H_{\mathrm{SO}} =& \; -\frac{q}{4 m^2} \left( g - 1 \right) \vct S \cdot 
(\vct E \times \vct \pi - \vct \pi\times\vct E) \,,
\end{align}
\end{subequations}
where $\vec \pi$, in the latter equation,
takes the role of the quantum-mechanical kinetic momentum 
operator given in Eq.~\eqref{eq:kinmom}.
This establishes the functional form 
of the spin--orbit interaction for arbitrary spin.

%
%
\section{Kinematic Corrections for Constant Fields}
\label{sec3}

%
%
\subsection{Constant Magnetic Field for Spin--1/2}
\label{sec31}

For spin-1/2, 
we set $\vec S = \vec\sigma/2$ and concentrate on 
a comparison with the literature,
notably, Refs.~\cite{WiMoJe2022} and~\cite{Je2024fw}.
For the light fermion,
we neglect the anomalous magnetic moment and set $g=2$. With $\vec\pi = m \gamma \vec v$, one finds
\begin{align}
 H_{\mathrm{spin}}^{(t),g=2} = & \;
-\frac{gq}{2m \gamma} \vct S \cdot \vct B
\nonumber\\
& \;
+\frac{q}{2 m^2 \gamma} \left( 2 - \frac{2 \gamma}{\gamma + 1}
\right) \vct S \cdot (\vct \pi\times\vct E)
\nonumber\\
=& \; -\frac{gq}{2m \gamma} \vct S \cdot \vct B
+\frac{q}{m^2 \gamma (\gamma + 1)}
\vct S \cdot (\vct \pi\times\vct E) .
 \label{eq:g2}
\end{align}
This result is consistent with
Eqs.~(54)--(55) of Ref.~\cite{Haber2026}.
In the constant-field limit,
denoted by $\mapsto$, we can discard spatial and temporal derivatives of the fields.
Furthermore, we retain only 
terms linear in $\vec E$ or $\vec B$, and
discard $\vec E^2$, $\vec B^2$, and $\vec E \cdot \vec B$ terms.
However, we must retain momentum 
commutators until the magnetic coupling has been extracted.
The decisive relations are
\begin{subequations}
\begin{align}
 [\pi^i,\pi^j]= & \; \ii q\epsilon^{ijk} B^k,
\qquad
 (\sigpi)^2=\vec\pi^{\,2}-q\vec\sigma\cdot\vec B,\label{eq:pauli}\\
 (\sigpi)^{2n}&=(\vec\pi^{\,2}-q\vec\sigma\cdot\vec B)^n \nonumber\\
 \scmap & \; (\vec\pi^{\,2})^n-nq(\vec\pi^{\,2})^{n-1}\vec\sigma\cdot\vec B.
 \label{eq:magreplacement}
\end{align}
\end{subequations}
We have assumed a constant magnetic field; hence, $[\vec\pi^{\,2},\vec\sigma\cdot\vec B]\mapsto 0$.
In the last column of Table~\ref{table1}, we focus on the 
magnetic spin term that is linear in the field.

\begin{table*}[th!]
\begin{center}
\begin{minipage}{0.93\linewidth}
\begin{center}
\caption{\label{table2} 
Kinematic corrections to the interaction with
a constant electric field are compared with
the literature, notably Refs.~\cite{WiMoJe2022,Je2024fw}.
The fivefold commutator reduces to $16(\vec p^{\,2})^2[\sigp,\sige]$; the other 
two eighth-order structures vanish by Eq.~\eqref{eq:anticomm}.}
\renewcommand{\arraystretch}{1.93}
\begin{tabular}{c@{\hspace*{0.2cm}}c@{\hspace*{0.2cm}}c}
\hline
\hline
Source & FW Term & Spin--Orbit Part \\
\hline
Eq.~(66) of Ref.~\cite{WiMoJe2022}; Eq.~(17) of Ref.~\cite{Je2024fw} 
& $\displaystyle-\frac{\ii q}{8m^2}[\sigpi,\sige]$ & $\displaystyle-\frac q{4m^2}\sop$ \\[2ex]
Eq.~(72) of Ref.~\cite{WiMoJe2022}; Eq.~(18) of Ref.~\cite{Je2024fw} 
& $\displaystyle\frac{5\ii q}{128m^4}[(\sigpi)^2,\{\sigpi,\sige\}]$ & $0$ \\[2ex]
Eq.~(72) of Ref.~\cite{WiMoJe2022}; Eq.~(18) of Ref.~\cite{Je2024fw} 
& $\displaystyle\frac{3\ii q}{64m^4}\{(\sigpi)^2,[\sigpi,\sige]\}$ 
& $\displaystyle\frac{3q\vec p^{\,2}}{16m^4}\sop$ \\[2ex]
Eq.~(19) of Ref.~\cite{Je2024fw} 
& $\displaystyle-\frac{5\ii q}{1024m^6}[\sigp,[\sigp,
[\sigp,[\sigp,[\sigp,\sige]]]]]$ 
& $\displaystyle-\frac{5q(\vec p^{\,2})^2}{32m^6}\sop$ \\[2ex]
Eq.~(19) of Ref.~\cite{Je2024fw} 
& $\displaystyle-\frac{\ii q}{32m^6}\{\sigp,\{\sigp,[\sigp,[\sigp,[\sigp,\sige]]]\}\}$ & $0$ \\[2ex]
Eq.~(19) of Ref.~\cite{Je2024fw} 
& $\displaystyle-\frac{\ii q}{48m^6}\{\sigp,\{\sigp,\{\sigp,\{\sigp,[\sigp,\sige]\}\}\}\}$ & $0$ \\[2ex]
\hline
\hline
\end{tabular}
\end{center}
\end{minipage}
\end{center}
\end{table*}

Since $\vec\pi=\gamma m\vec v$, the Lorentz factor satisfies
\begin{align}
 \gamma=& \; (1-\vec v^{\,2})^{-1/2}
 =\left(1-\frac{\vec\pi^{\,2}}{\gamma^2m^2}\right)^{-1/2} \,,
\\
 \gamma =& \; \sqrt{ 1 + \frac{\vec\pi^{\,2}}{m^2} } \,.
\end{align}
Thus, with the convention $\chi^2=\vec\pi^{\,2}/m^2$,
\begin{equation}
 \gamma=\sqrt{1+\chi^2},\qquad
 \frac1\gamma=1-\frac{\chi^2}{2}+\frac{3 \chi^4}{8}-\frac{5 \chi^6}{16} 
+ \calO(\chi^8).
\end{equation}
The kinematic corrections to the interaction with 
a constant magnetic field are obtained as follows,
\begin{align}
 H_B \scmap & \; -\frac q{2m\gamma}\vec\sigma\cdot\vec B \nonumber \\
 =& \;
 -\frac q{2m}\left(1-\frac{\chi^2}{2} +
  \frac{3 \chi^4}{8}-\frac{5 \chi^6}{16}+ \calO(\chi^8) \right)\vec\sigma\cdot\vec B.
\end{align}
This is in full agreement with the sum of the entries
in Table~\ref{table1}, as inferred from 
Refs.~\cite{WiMoJe2022} and~\cite{Je2024fw}.
The results are also in agreement with formulas given in 
Refs.~\cite{ChenChiou2014,ChiouChen2016,PatkosYerokhinPachucki2016,ChenMeiZhouQiao2023}.

%
%
\subsection{Constant Electric Field for Spin--1/2}
\label{sec32}

To compare the electric-field terms with Refs.~\cite{WiMoJe2022,Je2024fw}, we take a static electric field with $\vec B=0$, and choose $\vec A=0$,
so that $\vec\pi=\vec p$. The following replacements
are relevant under these conditions:
\begin{align}
 [\sigp,\sige]&\scmap-2\ii\,\sop,\label{eq:comm}\\
 \{\sigp,[\sigp,\sige]\}&=[(\sigp)^2,\sige]
 =[\vec p^{\,2},\sige]\scmap0.\label{eq:anticomm}
\end{align}
The last equality holds because the components of $\vec p$ commute; the final arrow discards field gradients.
The time-derivative piece $D$ and the quadratic-field piece $Q$ of 
Eq.~(19) of Ref.~\cite{Je2024fw} vanish in the stated limit.
The commutator in Eq.~\eqref{eq:comm} must be retained,
even if the fields are constant,
because of the noncommutativity of the Pauli matrices.

We use the Thomas-subtraction identity
\begin{equation}
 \frac1\gamma\left(2-\frac{2\gamma}{\gamma+1}\right)=\frac2{\gamma(\gamma+1)}.
\end{equation}
With $x^2=\vec p^{\,2}/m^2$, the full spin-$1/2$ result,
including the kinematic corrections, is
\begin{align}
 H_{\rm SO}\scmap & \; -\frac q{2m^2\gamma(\gamma+1)}\sop 
 \nonumber\\
 =& \; -\frac q{2m^2}\left(\frac12-\frac{3x^2}{8}+\frac{5x^4}{16}+\cdots\right)\sop.
\end{align}
This is in full agreement with the sum of the entries
in Table~\ref{table2}, as inferred from 
Refs.~\cite{WiMoJe2022} and~\cite{Je2024fw},
and with formulas given in
Refs.~\cite{ChenChiou2014,ChiouChen2016,PatkosYerokhinPachucki2016,ChenMeiZhouQiao2023}.

%
%
\subsection{General Spin}
\label{sec33}

For general spin, the 
kinematic corrections to the constant-field interactions
are encoded in Eq.~\eqref{eq:Hspin},
which is the sum of the two terms
$H_{\mathrm{M}}^{(S)}$ and 
$H_{\rm SO}^{(S)}$ that carry the kinematic
corrections in their $\gamma$ factors,
\begin{subequations}
\begin{align}
 H_{\mathrm{M}}^{(S)}
 =& \; -\frac{gq}{2m\gamma}\vct S\cdot\vct B
 + \frac{q(g-2)}{2m^3\gamma(\gamma+1)}
 \nonumber\\
 & \; \times \Bigl[(\vct S\cdot\vct\pi)(\vct\pi\cdot\vct B)
              -\vct\pi^{\,2}\vct S\cdot\vct B\Bigr]\,,
 \label{eq:generalM}
\\
 H_{\rm SO}^{(S)}=& \;
 -\frac{gq}{2m^2\gamma}\vec S\cdot(\vec E\times\vec\pi)
 \nonumber\\
 & \; + \frac q{m^2(\gamma+1)}\vec S\cdot(\vec E\times\vec\pi) \,.
 \label{eq:generals}
\end{align}
\end{subequations}
The first term in $H_{\rm SO}^{(S)}$ is the 
magnetic-moment contribution, and it carries a different
kinematic dependence than the 
second term, which is due to the Thomas precession.
For the electric-field expansion, we use $\vec A=0$,
so that $\vec\pi=\vec p$, as in Sec.~\ref{sec32}. Expanding in
$\chi^2 = \vec \pi^{\,2}/m^2$ and $x^2 = \vec p^{\,2}/m^2$ gives
\begin{subequations}
\label{constraints}
\begin{align}
& H_{\mathrm{M}}^{(S)} = -\frac{gq}{2m}
 \left(1-\frac{\chi^2}{2}+\frac{3\chi^4}{8}
           -\frac{5\chi^6}{16}+\calO(\chi^8)\right)\vct S\cdot\vct B
\nonumber\\
& \; + \frac{q(g-2)}{4m^3}
 \left(1-\frac{3\chi^2}{4}+\frac{5\chi^4}{8}
             +\calO(\chi^6)\right)
\nonumber\\
& \; \times \Bigl[(\vct S\cdot\vct\pi)(\vct\pi\cdot\vct B)
             -\vct\pi^{\,2}\vct S\cdot\vct B\Bigr]\,,
 \label{eq:generalMexp}
\\
& H_{\rm SO}^{(S)} = -\frac{g\,q}{2m^2}
 \left(1-\frac{x^2}{2}+\frac{3x^4}{8}+\calO(x^6)\right)\Sop
\nonumber\\
& \; \qquad +\frac q{2m^2}\left(1-\frac{x^2}{4}+\frac{x^4}{8}+\calO(x^6)\right)\Sop.
 \label{eq:generalsexp}
\end{align}
\end{subequations}
Equation~\eqref{eq:generals} is consistent with Eq.~(7)
of Ref.~\cite{BaMiTe1959}.
In this context, we recall a statement about arbitrary spin and arbitrary $g$ on p.~435
of Ref.~\cite{BaMiTe1959}.

\section{Magnetic-Octupole Term}
\label{sec4}

\subsection{Allowed Multipole Moments}
\label{sec:selection}

We consider a composite particle of spin $S$ (for a nucleus, $S \equiv I$) with
a multipole moment of rank $\ell$, where $\ell = 1$ denotes a dipole, $\ell =
2$ a quadrupole, and $\ell = 3$ an octupole moment. Following the usual
convention, the static moments are defined in the rest frame of the particle as
the expectation values in the substate of maximal projection $M = S$
(spectroscopic moments).  By the Wigner--Eckart theorem, the diagonal matrix
element of the spherical tensor component $T^\ell_q$ is proportional to the
Clebsch--Gordan coefficient $C^{SM}_{S M \, \ell q}$. This coefficient vanishes
unless $q = 0$, since the projections must satisfy $M + q = M$, and unless the
triangle condition $|S - S| \leq \ell \leq S + S$ holds. Hence,
\begin{equation}
\label{diag}
\langle S M | T^{\ell}_{0} | S M \rangle \neq 0
\qquad
\Longrightarrow
\qquad
\ell \leq 2S \,.
\end{equation}
Consequently, spin-$1/2$ particles can carry at most a dipole moment, spin-$1$
particles can carry at most a quadrupole moment, and spin-$3/2$ particles can
carry at most an octupole moment.

Parity provides a further restriction. Electric moments E$\ell$ have parity
$(-1)^\ell$ and magnetic moments M$\ell$ have parity $(-1)^{\ell+1}$. For a
state of definite parity, the probability density is even; thus, the diagonal
matrix elements of parity-odd operators vanish.  Only even-rank electric and
odd-rank magnetic  moments survive; time-reversal invariance leads to the same
conclusion. Together with Eq.~\eqref{diag}, this shows that spin $3/2$ is the
lowest spin that permits a nonvanishing magnetic-octupole moment. 

\subsection{Electric Quadrupole Term}
\label{sec:quadrupole}

We first recall how the quadrupole term is obtained for arbitrary spin, because
it serves as the template for the octupole case. The {\em ansatz} for the
quadrupole tensor is
\begin{equation}
\label{quadrupole}
Q^{ij} = \frac{3 Q_E}{S (2S-1) } \, (S^i \, S^j)^{(2)} \,,
\end{equation}
where the irreducible ($\ell = 2$) component of the second-rank spin
tensor is
\begin{equation}
\label{eq:S2}
(S^i \, S^j)^{(2)} =
\frac12 \, (S^i \, S^j + S^j \, S^i) -
\frac{\delta^{ij}}{3} \, S (S + 1) \,,
\end{equation}
and we recall that $\vec S^{\,2} = S (S + 1)$.
The normalization follows from the requirement that the axial
element in the substate $M=S$ equals $Q_E$,
\begin{align}
& \langle S, M=S | Q^{zz} | S, M=S \rangle
\nonumber\\
& \quad = \frac{3 Q_E}{S (2S-1) } \left[
S^2 - \tfrac13 S(S+1) \right]
= Q_E \,.
\end{align}
The factor $S(2S-1)$ in the denominator is consistent with the vanishing of the
quadrupole moment for $S=0$ and $S=1/2$.  Considering that the classical energy
of a quadrupole in an external electric field is~\cite{Ja1999},
\begin{equation}
\label{eq:HQclass}
H_Q = -\frac16 \, Q^{ij} \, \nabla^i \, E^j \,,
\end{equation}
the quadrupole term in the Hamiltonian becomes
\begin{equation}
\label{eq:HQ}
H_Q = -\frac12 \,
\frac{Q_E}{S (2S-1) } \, (S^i \, S^j)^{(2)}  \,
\nabla^i \, E^j \,.
\end{equation}

\subsection{Irreducible Third-Rank Spin Tensor}
\label{sym}

The octupole case requires the irreducible ($\ell = 3$) component of the
product of three spin matrices. Because the result is  contracted with the
Cartesian field gradient $\nabla^i \nabla^j B^k$, we work in Cartesian
coordinates and follow the decomposition of Ref.~\cite{ItRe2022}. Let
\begin{equation}
T^{ijk} = S^i \, S^j \, S^k \,.
\end{equation}
Its totally symmetric part is
\begin{multline}
S^{ijk} = T^{(ijk)} =
\frac16 \, \biggl( T^{ijk} + T^{jki} + T^{kij} \\
+ T^{jik} + T^{kji} + T^{ikj} \biggr) \,.
\end{multline}
The $\ell=3$ component is obtained by subtracting the trace part.
With the trace vector (summation over repeated indices is implied)
\begin{align}
\label{eq:alpha}
\alpha^k = & \; \delta^{ij} S^{ijk}
= \frac13 \, \left( \delta^{ij} \, T^{ijk} +
\delta^{ij} \, T^{ikj} +
\delta^{ij} \, T^{kij} \right)
\nonumber\\
= & \; \frac13 \, \left(
S^m S^m S^k + S^m S^k S^m + S^k S^m S^m
\right) \,,
\end{align}
the trace part is
\begin{equation}
K^{ijk} = \frac15 \, \left(
\alpha^i \, \delta^{jk} +
\alpha^j \, \delta^{ik} +
\alpha^k \, \delta^{ij} \right) \,,
\end{equation}
which fulfills $\delta^{ij} K^{ijk} = \alpha^k$. Consequently,
\begin{equation}
\label{eq:S3}
( S^i \, S^j \, S^k)^{(3)} = S^{ijk} - K^{ijk}
\end{equation}
is totally symmetric and traceless.
Using the angular-momentum commutation relations, the trace vector
simplifies to 
\begin{equation}
\label{eq:alpha-simplified}
\alpha^k = \tfrac13 \, S^k \, \left[ 3 S(S+1) - 1 \right] \,.
\end{equation}
This can be shown as follows. Because
$\vec S^{\,2} = S^m S^m$ commutes with $S^k$, the trace vector of
Eq.~\eqref{eq:alpha} can be written as
\begin{equation}
\label{tosimpl}
\alpha^k = \tfrac13 \,
( 2 S^k \vec S^{\,2} + S^m S^k S^m ) \,.
\end{equation}
With the identity
$A B A = \tfrac12 ([A, [B, A]] + A^2 B + B A^2)$,
the remaining term becomes
\begin{equation}
S^m S^k S^m
= \tfrac12 [S^m, [S^k, S^m]] + S^k \, \vec S^{\,2} \,.
\end{equation}
The double commutator is
\begin{multline}
[S^m, [S^k, S^m]] =
[S^m, \ii \epsilon^{k m \ell} S^\ell]
\\
= (\ii)^2 \epsilon^{k m \ell} \epsilon^{m \ell j} S^j =
- 2 \delta^{k j} S^j = - 2 S^k \,,
\end{multline}
so that
\begin{equation}
S^m S^k S^m
= S^k \, \vec S^{\,2} - S^k \,.
\end{equation}
Equation~\eqref{tosimpl} thus simplifies to
\begin{equation}
\alpha^k =
\tfrac13 \, ( 3 S^k \vec S^{\,2} - S^k ) =
\tfrac13 \, S^k \, [3 S(S+1) - 1] \,,
\end{equation}
which is Eq.~\eqref{eq:alpha-simplified}. 

\subsection{Normalization and Octupole Hamiltonian}
\label{sec4-H}
In analogy with Eq.~\eqref{quadrupole}, we follow the {\em ansatz}
\begin{equation}
\label{eq:Omega}
\Omega_M^{ijk} =
\frac{5 \Omega_M}{S (S-1) (2S-1) } \,
( S^i \, S^j \, S^k)^{(3)}
\end{equation}
and fix the normalization by requiring that the axial element in the substate $M=S$ equals the 
Cartesian magnetic-octupole moment $\Omega_M$. Indeed, with Eq.~\eqref{Szzz} given below,
\begin{multline}
\langle S, M=S | \Omega_M^{zzz} | S, M=S \rangle
= \frac{5 \Omega_M}{S (S-1) (2S-1) } \\
\times
\left[ S^3 - \tfrac15 \, S \left( 3 S (S+1) - 1 \right) \right]
= \Omega_M \,.
\label{hurray}
\end{multline}
The factor $S(S-1)(2S-1)$ is consistent with the vanishing of the octupole
moment for $S=0$, $S=1/2$, and $S=1$.  We have employed the following result,
which is obtained from Eqs.~\eqref{eq:S3} and~\eqref{eq:alpha-simplified},
\begin{multline}
\label{Szzz}
( S^z \, S^z \, S^z)^{(3)} = ( S^z )^3 - \frac35 \, \alpha^z
\\
= ( S^z )^3 - \frac15 \, S^z \left[ 3 S (S+1) - 1 \right] \,.
\end{multline}
The above formula is the analog of the expression $(S^z)^2 - \tfrac13 \, S(S+1)$
encountered in the quadrupole case [see Eq.~\eqref{eq:S2}].
The classical Hamiltonian for a magnetic octupole (MO) 
in an external magnetic field is
\begin{equation}
\label{eq:HMOclass}
H_{\rm MO} = - \frac16 \, \Omega_M^{ijk} \, \nabla^i \nabla^j B^k  \,.
\end{equation}
Inserting Eq.~\eqref{eq:Omega}, we obtain the magnetic-octupole term
in the Hamiltonian,
\begin{equation}
\label{eq:HM}
H_{\rm MO} = - \frac56 \, \frac{ \Omega_M }{S (S-1) (2S-1) } \,
( S^i \, S^j \, S^k)^{(3)} \, \nabla^i \nabla^j B^k \,.
\end{equation}
This term can be nonzero for $S \geq 3/2$, in particular for
spin-$3/2$ nuclei, for which it contributes in first order to the
hyperfine splitting of electronic levels with $J\geq 3/2$. The relation
between $\Omega_M$, as defined by the normalization $\langle \Omega_M^{zzz}
\rangle = \Omega_M$ and the prefactor $-1/6$ in Eq.~\eqref{eq:HMOclass}, and the
convention used for tabulated nuclear octupole
moments~\cite{Sc1955,BeloyDereviankoJohnson2008} is clarified in the Appendix.

\section{Discussion and Conclusions}
\label{sec5}

\subsection{Spin-3/2 Breit Hamiltonian}
\label{sec:breit}

Combining the results of Secs.~\ref{sec2} and~\ref{sec4} with the kinematic
correction, the Darwin term, and the electric-quadrupole and the
magnetic-octupole term, we obtain the single-particle Breit Hamiltonian for
particles with spin up to $3/2$ (in natural units),
\begin{multline}
\label{eq:Hbreit}
H = \frac{\vec \pi\,^2}{2m} - \frac{\vec \pi\,^4}{8 m^3} + q A^0
- \frac{q \, \gtilde}{2m} \vec S \cdot \vec B
\\
- \frac{q}{6} r_E^2 \vec \nabla \cdot \vec E
- \frac{q (\gtilde-1)}{4 m^2} \vec S \cdot
\left( \vec E \times \vec \pi - \vec \pi \times \vec E \right )
\\
- \frac12 \, \frac{Q_E}{S (2 S - 1)}  \, (S^i S^j)^{(2)} \,
\nabla^i E^j
\\
- \frac56 \, \frac{ \Omega_M }{S (S-1) (2S-1) }
( S^i \, S^j \, S^k)^{(3)} \, \nabla^i \nabla^j B^k \,.
\end{multline}
This Hamiltonian, together with the higher-order correction terms
from Sec.~\ref{sec3}, is the main result of this work.  Here, $\vec\pi = \vec
p - q \vec A$, the $S^i$ are the spin matrices, which fulfill $[S^i, S^j] = \ii
\epsilon^{ijk} S^k$, $r_E$ is the charge radius, and $Q_E$ and $\Omega_M$ are
the spectroscopic electric-quadrupole and magnetic-octupole
moments in the Cartesian normalization of
Sec.~\ref{sec4}. The quadrupole and octupole terms are absent for $S < 1$ and
$S < 3/2$, respectively: the corresponding irreducible spin tensors vanish
identically, and the moments are forbidden by Eq.~\eqref{diag}. For $S \geq 2$,
higher multipole moments, starting with the electric hexadecapole moment,
become allowed and must be considered.
The coefficients of
the multipole terms are derived by matching them to the classical multipole
energies (Sec.~\ref{sec4}), while the coefficient of the spin--orbit
term is determined by the $\gtilde$ factor and Lorentz covariance
(Sec.~\ref{sec2}).

Some remarks on the 
term $- \frac{q}{6} r_E^2 \vec \nabla \cdot \vec E$ 
in Eq.~\eqref{eq:Hbreit} are in order.
In writing this term, we absorb the nuclear Darwin contribution into the
definition of the mean-square charge radius 
that multiplies the scalar electric contact
interaction $\nabla \cdot \vec E$.
This convention follows 
papers by Puchalski and Pachucki~\cite{PuPa2008} and
Zatorski and Pachucki~\cite{ZaPa2010}. In particular, in the 
text following Eq.~(19) of Ref.~\cite{WiPuPa2014},
it is explicitly stated that the Darwin term 
is included in the definition of the nuclear 
radius contribution ``for convenience''.
For a spin-$3/2$ nucleus
of charge $q_N=Ze$, the term 
$r_E^2$ needs to be understood
as $r_E^2 \equiv \langle r^2\rangle_{S=3/2}^{\mathrm{full}}$,
where $\langle r^2\rangle_{S=3/2}^{\mathrm{full}}$ parametrizes the
complete coefficient of this operator at the order considered.
A separate nuclear Darwin term must therefore not be added to it.
For spin-$1/2$, the analogous choice is the Friar--Martorell--Sprung
convention~\cite{FrMaSp1997}.
Recent applications also incorporate Darwin
contributions into effective radius parameters~\cite{ZaPaPa2022,AdJe2026};
these applications do not, by themselves, determine the conversion for
spin-$3/2$ nuclei.

The distinction matters when interpreting the historical radius inputs
for the spin-$3/2$ nuclei $^{7}\mathrm{Li}$ and $^{9}\mathrm{Be}$.
Specifically, Puchalski and Pachucki~\cite{PuPa2008} use
$r_{\mathrm{ch}}(^{7}\mathrm{Li})=2.39(3)\,\mathrm{fm}$ and
$r_{\mathrm{ch}}(^{9}\mathrm{Be})=2.519(12)\,\mathrm{fm}$ in
their entries in Table~III of Ref.~\cite{PuPa2008}.
The captions of Tables~VII and VIII of Ref.~\cite{PuPa2008}
specify these same 
values as the reference radii for their respective isotope-shift
determinations. The given radii are external inputs, taken from the compilation
of de Jager \textit{et al.}~\cite{DeJager1974} and the
$^{9}\mathrm{Be}$ electron-scattering analysis of Jansen
\textit{et al.}~\cite{Jansen1972}, respectively.
The latter analyses of the charge-density of the 
mentioned spin-$3/2$ nuclei do not explicitly supply the relativistic
matching needed to identify their quoted radii with the full contact
radius adopted here ({\em i.e.}, they do not 
specify which conventions had originally been
adopted for the Darwin terms). Thus, 
the spin-$3/2$ Darwin convention underlying the
quoted values for the nuclear charge radii 
remains unspecified. We adopt the above Hamiltonian
in Eq.~\eqref{eq:Hbreit}
for the present work and defer a detailed comparison with
electric-monopole form-factor definitions, and 
electric-quadrupole form-factor, including the separation of
structural and Darwin--Foldy contributions, to Ref.~\cite{InPrep}.

\subsection{Comparison with Previous Results}
\label{sec:comparison}

\textit{Spin-$1/2$ Case.---}If we replace the spin operators in
Eq.~\eqref{eq:Hbreit} by those for spin-$1/2$, $\vec S = \vec\sigma/2$, and set
$\gtilde=2$, the quadrupole and octupole terms are absent, and the magnetic
term becomes $-(q/2m)\, \vec\sigma \cdot \vec B$.  With $\vec\pi \times \vec E
= - \vec E \times \vec \pi - \ii \, \vec\nabla \times \vec E$, the spin--orbit
term becomes
\begin{equation}
-\frac{q}{8 m^2} \left[ 2 \, \vec\sigma \cdot
(\vec E \times \vec \pi)
+ \ii \, \vec\sigma \cdot (\vec\nabla \times \vec E) \right] \,,
\end{equation}
in agreement with the FW Hamiltonian of a Dirac particle~\cite{FoWo1950}
(ignoring the anomalous magnetic-moment correction). The Darwin term $-q \,
\vec\nabla \cdot \vec E/(8 m^2)$ of a pointlike Dirac particle corresponds, in
the convention of Eq.~\eqref{eq:Hbreit}, to $r_E^2 = 3/(4 m^2)$, i.e., to the
Darwin--Foldy term~\cite{FrMaSp1997}.

\textit{Classical Limit.---}For homogeneous, static fields and with
$\vec\pi \to m \vec v$, the Heisenberg equation of motion generated by
Eq.~\eqref{eq:HMSO} is
\begin{equation}
\label{eq:BMTlimit}
\frac{\dd \vec S}{\dd t} = \frac{q}{m} \, \vec S \times
\left[ \frac{\gtilde}{2} \, \vec B
- \frac{\gtilde-1}{2} \, \vec v \times \vec E \right] \,.
\end{equation}
This is the low-velocity limit ($\gamma \to 1$) of the
Bargmann--Michel--Telegdi (BMT) equation~\cite{BaMiTe1959,Ja1999}, where the
coefficient $\gtilde/2 - \gamma/(\gamma+1)$ of the electric-field term reduces
to $(\gtilde-1)/2$. The BMT equation describes a classical spin of arbitrary
magnitude, consistent with the spin 
independence of the coefficients in Eq.~\eqref{eq:HMSO}.
The present derivation identifies the two contributions to the coefficient
$\gtilde-1$ separately and provides the required Hermitian operator ordering in
quantum mechanics.

\textit{Effective Field Theory.---}In nonrelativistic QED (NRQED)~\cite{CaLe1986},
with coefficients normalized to Pauli matrices
($\vec\sigma=2\vec S$ for spin $1/2$), the relation $c_S
= 2 c_F - 1$ between the coefficients of the spin--orbit and Fermi terms is a
consequence of reparametrization invariance~\cite{LuMa1992,Ma1997}, i.e., of
the Lorentz invariance of the underlying theory. Our result, which implies that
$c_F=\frac{\gtilde}{2}$ and $c_S=2c_F-1=\gtilde-1$, is consistent with this
relation. The present derivation provides a transparent kinematic
interpretation, where $2 c_F$ originates from the rest-frame magnetic field and
$-1$ from Thomas precession, demonstrating that the argument is independent of
the spin magnitude. This result is consistent with considerations reported in
Ref.~\cite{HeHiSo2012}, which addresses Lorentz invariance in heavy-particle
effective theories for arbitrary spin (note that a discussion of octupole terms
is absent in Ref.~\cite{HeHiSo2012}).

The normalization in Eqs.~(2) and (3) of Ref.~\cite{EiMa2010} requires care.
Their coefficients $c_F$, $c_S$, $c_{W1}$, $c_{W2}$, and $c_{p'p}$ have the
Pauli normalization. With these coefficients, every term linear in the physical
spin in their Eq.~(2) requires $\vec S\to2\vec S$. For example, $c_F=g/2$ then
yields $H_{\mathrm M}=-gq\vec S\cdot\vec B/(2m)$.  Their Eq.~(6) already uses
this physical-spin normalization and agrees with Eq.~\eqref{eq:generalMexp}
through order $\vec\pi^{\,2}$.  The scalar Darwin coefficient $c_D$ and the
quadratic-spin coefficient $c_Q$ retain their stated values.

\textit{Orbital Angular Momentum.---}One may ask whether an analogous term
proportional to $\vb L\cdot\bigl(\vb E\times\vb\pi-\vb\pi\times\vb E\bigr)$
arises for the orbital angular momentum. For a homogeneous magnetic field, the
leading-order orbital coupling is $-(q/2m)\,\vb L\cdot\vb B$, {\em i.e.}, with the
$g$ factor normalized to the mass of the particle (Sec.~\ref{sec:so-defs}), the
orbital $g$ factor is $g_L = 1$. Formally applying the same two steps to $\vb
L$, specifically the transformation of the field into the rest frame and the
orbital part $\vb\omega_{\mathrm T}\cdot\vb L$ of the inertial term, reproduces
Eq.~\eqref{eq:HMSO} with $\vb S\to\vb L$ and $g\to g_L$. The resulting
coefficient $g_L - 1$ vanishes, indicating that there is no contribution
proportional to $\vb L\cdot(\vb E\times\vb\pi)$. This conclusion is consistent
with the Breit Hamiltonian of a spinless (Klein--Gordon) particle, which
contains no such term.

\subsection{Concluding Remarks}
\label{sec:conclu}

We have derived the Breit Hamiltonian for spin-$3/2$ particles with
internal structure, as given in Eq.~\eqref{eq:Hbreit}. Two ingredients are
central. The first is the magnetic-octupole term, Eq.~\eqref{eq:HM}, whose
operator structure follows from the irreducible Cartesian
decomposition of the third-rank spin tensor and whose prefactor
follows from matching to the classical octupole energy.
The second is the spin--orbit term, Eq.~\eqref{eq:HMSO}, whose
coefficient $\gtilde-1$ we have derived for arbitrary spin from the
definition of the $\gtilde$ factor and Lorentz covariance: the term
proportional to $\gtilde$ results from the magnetic field in the rest frame
of the particle, and the term $-1$ results from the Thomas precession,
which we have obtained from the Wigner rotation accompanying
noncollinear boosts. The resulting Hamiltonian reproduces the FW
Hamiltonian for spin $1/2$ and the low-velocity limit of the BMT
equation. Furthermore, as shown in Sec.~\ref{sec3}, 
the kinematic corrections to constant-field interactions
for spin-1/2 particles confirm several coefficients
in the sixth-order and eighth-order FW 
Hamiltonians~\cite{WiMoJe2022,Je2024fw}. 

It would be desirable to confirm Eq.~\eqref{eq:Hbreit} by a direct
implementation of the Rarita--Schwinger--Foldy--Wouthuysen program~\cite{RaSc1941}.
Such a calculation would also give access to higher-order corrections
to the Breit Hamiltonian, including terms beyond the leading relativistic corrections of order
$(Z\alpha)^4$ in Coulomb bound states.
The generalized FW transformation
for spin-1 particles is highly nontrivial~\cite{ZaPa2010},
and even more involved calculations are expected for spin $3/2$. The generalization of the FW transformation
to spin $3/2$ is left for future investigations.
The kinematic corrections
to constant-field interactions linear in the fields, 
derived in Eq.~\eqref{constraints},
are valid for any spin and thus constitute universal corrections whose presence is implied by the 
relativistic kinematics. 
For spin-1/2 particles, their presence is 
confirmed in Secs.~\ref{sec31} and~\ref{sec32} by comparison with 
Refs.~\cite{ChenChiou2014,ChiouChen2016,%
PatkosYerokhinPachucki2016,ChenMeiZhouQiao2023,%
WiMoJe2022,Je2024fw}.
The correction terms for constant magnetic and 
electric fields  therefore provide cross-checks for the 
generalized FW Hamiltonians once these become 
available from the Rarita--Schwinger--Foldy--Wouthuysen program.

\section*{Acknowledgements}

Support from the National Science Foundation (Grant No. PHY–2513220) is
gratefully acknowledged.  B.O.~is grateful for the support of the Council for
Higher Education Program for Hiring Outstanding Faculty Members in Quantum
Science and Technology, and the ISF Grant No. 2071390.

\section*{Data Availability}

The analytic formulas supporting this study are contained
in the article itself. No experimental or theoretical
numerical data were either generated or evaluated
within this study. The example nuclear 
octupole moment of ${}^{137}\mathrm{Ba}$ was
taken from the literature, and its numerical
value is explicitly given in the Appendix.

\section*{AI Use Disclosure}

Under the authors' direction, insightful conversations with {\tt Claude} and
{\tt ChatGPT} helped in identifying the term proportional to $g-2$
in Eq.~\eqref{eq:Hspin}, and in proofreading the manuscript. The authors
independently performed and verified all calculations, interpretations, and
scientific conclusions presented in this paper, and assume full and complete
responsibility for the work.

\appendix

\section*{Appendix: Conversion of the Octupole Moment}

The scalar nuclear magnetic octupole moment used by Schwartz~\cite{Sc1955} and
by Beloy, Derevianko, and Johnson~\cite{BeloyDereviankoJohnson2008} is not the
stretched $zzz$ component of the Cartesian tensor multiplying
$-\tfrac16\nabla^i\nabla^jB^k$. We derive the conversion from the
magnetization-density definition of the spherical multipole and identify the
literature passages that fix the convention. A reported $^{137}$Ba moment
provides a numerical example.
For a recent perspective on nuclear properties and
their identification using atomic spectroscopy, 
we refer to the review by Udrescu \emph{et al.}~\cite{UdrescuEtAl2026}.

We isolate the irreducible
rank-three magnetic coupling of a localized object to a smooth external
magnetic field.
We recall Eq.~\eqref{eq:HMOclass},
\begin{equation}
\label{HMrecalled}
H_{\rm MO} = - \frac16 \, \Omega_M^{ijk} \, \nabla^i \nabla^j B^k  \,,
\end{equation}
and Eq.~\eqref{hurray}, which states that
$\langle S, M=S | \Omega_M^{zzz} | S, M=S \rangle = \Omega_M$.
The magnetic field $\vec B$ in this case is the field generated by the orbiting electrons at the position of the nucleus. It can be obtained as follows. We write the current density of the electrons as
\begin{equation}
\vec J(\vec x) = e \sum_a \vec\alpha_a \, \delta^{(3)}(\vec x - \vec r_a) \,,
\end{equation}
where $e = -|e|$ denotes the electron charge,
the $\vec r_a$ are the electron coordinates,
$\vec x$ is the observation point, and $\vec\alpha_a$ is the 
Dirac current matrix for the $a$th electron;
the sum runs over the atomic 
electrons. Then, via the Biot--Savart law,
\begin{equation}
\vec B(\vec x) = \frac{e}{4\pi} \sum_a \vec\alpha_a \times
\frac{\vec x - \vec r_a}{| \vec x - \vec r_a|^3} \,.
\end{equation}
Since $\Omega_M^{ijk}$ is symmetric and trace-free,
only the symmetric, trace-free (STF) component of the field-derivative tensor $\nabla^i \nabla^j B^k$, which we denote as $(\nabla^i \nabla^j B^k)_{\stf}$, contributes to the hyperfine interaction due to the nuclear magnetic octupole moment.
For later reference, we define the magnetic-field derivative tensor as
\begin{equation}
G^{ijk}_{(e)} = \left. \left( 
\frac{\partial}{\partial x^{\langle i}}
\frac{\partial}{\partial x^{j\phantom{\langle}}}
B^{k \rangle}(\vec x) \right) \right|_{\vec x = \vec 0} \,.
\end{equation}
The angular brackets on Cartesian indices mean complete 
symmetrization and trace removal for the indices $i$, $j$, 
and~$k$. One can express $G^{ijk}_{(e)}$ as
\begin{equation}
G^{ijk}_{(e)} = -\frac{15 \, e}{4\pi} \sum_a  \frac{ r_a^{\langle i}
r_a^{\phantom{\langle} j} ( \vec\alpha_a \times \vec r_a)^{k \rangle} }{r_a^7} \,.
\end{equation}
We now return to the conversion of the 
conventions for the octupole moment.
On p.~389 of Ref.~\cite{Sc1955}, in Eq.~(52b) 
of the section \emph{Nuclear Moments},
the magnetic multipole moment is given. 
One sets $k=3$ in the cited equation;
no summation over $k$ is implied. The unnumbered equation
immediately below it expresses the moment through 
the magnetization density,
and the subsequent text defines $\Omega=-M_3$. 
With spherical component labels
and the operator notation restored, these definitions are
(in the notation of Ref.~\cite{Sc1955})
\begin{align}
\widehat M_{3q} =& \; -\int \dd^3x\,r^3 C_{3q}(\widehat{x})\,
\vec\nabla\cdot\bm{\Mden}(\vec x),
\label{eq:Schwartz}\\
C_{3q} =& \; \sqrt{\frac{4\pi}{7}}Y_{3q}, \\
\Omega =& \; -\langle I,I|\widehat M_{30}|I,I\rangle.
\label{eq:OmegaDef}
\end{align}
Here, $\bm{\Mden}$ is the magnetic-moment density; it is not the spherical
multipole operator $\widehat M_{3q}$. 
We have changed the notation for the 
spin from $S$ to $I$, because, in atomic physics, 
the spin in question is not that of a general spin-$3/2$ 
particle, but that of the atomic nucleus. Schwartz~\cite{Sc1955} 
writes the stretched expectation
value, whereas Eq.~\eqref{eq:Schwartz} restores the corresponding tensor operator.
Equation~\eqref{eq:OmegaDef} is adopted in Sec.~II of Ref.~\cite{BeloyDereviankoJohnson2008}, in the fourth
unnumbered equation following its Eq.~(1).
The third subequation of Eq.~(4) of Ref.~\cite{BeloyDereviankoJohnson2008}
defines the magnetic-octupole hyperfine constant by
$C=-\Omega\,\langle \gamma J,J|T^{(e)}_{(k=3) \, (q=0)}|\gamma J,J\rangle$.
Their nuclear vector-potential expansion and electronic tensor are 
Eqs.~(1) and~(2), respectively.

We now derive the conversion.
For a localized magnetization distribution, one expands
\begin{equation}
H=-\int \dd^3x\,\Mden^k(\vec x)B^k(\vec x).
\end{equation}
The second-order Taylor term is
\begin{equation}
H^{(2)}=-\frac12\int\dd^3x\,x^i x^j\Mden^k(\vec x)\,
\nabla^i \nabla^j B^k \,.
\end{equation}
Selecting its irreducible rank-three part and comparing with 
our formalism, one obtains
\begin{equation}
\Omega^{ijk}_M = 3\left[\int\dd^3x\,x^i x^j\Mden^k(\vec x)\right]_{\stf}.
\label{eq:cartDensity}
\end{equation}
The factor $3$ follows from the ratio $(1/2!)/(1/3!)$. 
One introduces constant STF basis tensors $\Yc_{3q}^{ijk}$ by
\begin{equation}
r^3 C_{3q}(\widehat{x}) = \Yc_{3q}^{ijk} \, x^i \, x^j \, x^k \,.
\label{eq:Ybasis}
\end{equation}
Integrating Eq.~\eqref{eq:Schwartz} by parts, with vanishing boundary terms, gives
\begin{align}
\widehat M_{3q} &=\int\dd^3x\,\Mden^k\,\nabla^k [r^3C_{3q}]
\notag\\
& = 3 \, \Yc_{3q}^{ijk} \, \int\dd^3x\,x^i x^j \, \Mden^k
= \Yc_{3q}^{ijk} \Omega_M^{ijk} \,.
\label{eq:physicalMap}
\end{align}
We recall that the contraction with an STF basis tensor
already projects the integrand onto its STF part.
Since $C_{30}=\tfrac12 \, (5n_z^3-3n_z)$, where $n_z=x^z/r$, 
the nonzero components of $\Yc^{ijk}_{30}$ are
\begin{subequations}
\begin{align}
\Yc_{30}^{zzz}= & \; 1, \\
\Yc_{30}^{xxz} =& \; \Yc_{30}^{xzx} = \Yc_{30}^{zxx} = -\frac12 \,, \\
\Yc_{30}^{yyz} =& \; \Yc_{30}^{yzy} = \Yc_{30}^{zyy} = -\frac12 \,.
\label{eq:Ycomponents}
\end{align}
\end{subequations}
For any STF tensor $A^{ijk}$,
\begin{equation}
\Yc_{30}^{ijk} \, A^{ijk} = A^{zzz}-\frac32(A^{xxz}+A^{yyz})
= \frac52 A^{zzz},\label{eq:q0Contraction}
\end{equation}
where $A^{xxz}+A^{yyz}+A^{zzz}=0$. Thus,
\begin{equation}
\widehat M_{30}=\frac52 \, \Omega_M^{zzz} \,.
\end{equation}
This is an operator equality.
From Eq.~\eqref{eq:OmegaDef},
we have
\begin{equation}
-\Omega = \langle I,I|\widehat M_{30}|I,I\rangle =
\langle I, I | \frac52 \, \Omega_M^{zzz} | I, I \rangle 
= \frac52 \Omega_M \,,
\end{equation}
where we have used Eq.~\eqref{hurray}, rewritten for the nuclear spin $I$.
This means that the conversion formula from 
Refs.~\cite{Sc1955,BeloyDereviankoJohnson2008} to our formalism is 
\begin{equation}
\Omega_M = -\frac25 \Omega \,.
\end{equation}
This conversion factor is somewhat 
non-obvious but important for the conversion of the 
magnetic-octupole part of the \eqref{eq:Hbreit}
into the conventions used for the hyperfine splittings
of atom with spin-$3/2$ nuclei.
A few further remarks are in order.
The inverse of Eq.~\eqref{eq:physicalMap} is
\begin{equation}
\Omega_M^{ijk} = \frac25 \, \sum_{q=-3}^{3} \, \left( \Yc_{3q}^{ijk} \right)^* \, 
\widehat M_{3q}.
\end{equation}
Using $\Yc^*_{3q} = (-1)^q \, \Yc_{3\,-q}$, the octupole Hamiltonian,
in the conventions of Refs.~\cite{Sc1955,BeloyDereviankoJohnson2008},
becomes
\begin{equation}
H_{M3}=\sum_q(-1)^q\widehat M_{3q}T^{(e)}_{3,-q},\qquad
T^{(e)}_{3q}=-\frac1{15} \Yc_{3q}^{ijk} \, 
G_{(e)}^{ijk} \,,
\label{eq:fieldTensor}
\end{equation}
where $G_{(e)}^{ijk}$ is the magnetic-field 
derivative tensor.
This is the local-field realization of the spherical scalar product used in
Ref.~\cite{BeloyDereviankoJohnson2008}. In particular,
\begin{equation}
T^{(e)}_{30}=-\frac16G_{(e)}^{zzz},\qquad
C=-\Omega\langle T^{(e)}_{30}\rangle_J
=\frac\Omega6\langle G_{(e)}^{zzz}\rangle_J.
\label{eq:Ccheck}
\end{equation}
As a numerical example, we consider the spin-$3/2$ nucleus $^{137}$Ba.
Lewty \emph{et al.}~\cite{Lewty2013} report, 
from their combined hyperfine analysis,
\begin{equation}
\Omega(^{137}\mathrm{Ba})=+0.05061(56)\,\munb \,.
\end{equation}
It is explicitly stated in the text following Eq.~(16) of Ref.~\cite{Lewty2013} that the octupole sign
convention has been changed to agree with 
Schwartz~\cite{Sc1955}. This makes the result
particularly useful for the present normalization comparison. The unit is the \emph{nuclear} magneton times a barn, 
with $1\,\mathrm b=100\,\mathrm{fm}^2$.
In our conventions, we obtain
\begin{equation}
\Omega_M(^{137}\mathrm{Ba})= -0.02024(22)\,\munb \,,
\end{equation}
with a negative sign.

\end{document}